\documentclass[conference,letterpaper]{IEEEtran}

\usepackage[utf8]{inputenc} 
\usepackage[T1]{fontenc}
\usepackage{url}
\usepackage{ifthen}
\usepackage{cite}
\usepackage{graphicx}
\usepackage{algorithm}
\usepackage{algorithmic}
\usepackage{color}
\usepackage{amssymb}

\usepackage[cmex10]{amsmath} % Use the [cmex10] option to ensure complicance
\newtheorem{remark}{Remark}

\begin{document}
\title{Ultra-Low-Rate Semantic Text Compression with Anchored Language Models} 

\author{\IEEEauthorblockN{Jinheng Zhang}
\IEEEauthorblockA{
\textit{University of Pennsylvania}\\
%Philadelphia, PA 19104, USA \\
jinhengz@seas.upenn.edu}
\and
\IEEEauthorblockN{Tara Javidi}
\IEEEauthorblockA{
\textit{University of California, San Diego}\\
%La Jolla, CA 92093, USA \\
tjavidi@ucsd.edu}
\and
\IEEEauthorblockN{Shirin Saeedi Bidokhti}
\IEEEauthorblockA{
\textit{University of Pennsylvania}\\
%Philadelphia, PA 19104, USA \\
saeedi@seas.upenn.edu}
}
\maketitle

\begin{abstract}
We study semantic text compression in the ultra-low-rate regime, where the decoder need not reproduce the source sentence exactly but should preserve its meaning under a semantic similarity measure. We propose Anchored Channel Simulation with Language Models (ACSLM), a two-stage compression scheme that extracts a compact anchor description for shared candidate reconstructions generation. The encoder first transmits selected anchor tokens and their positions, which condition a shared masked language model and concentrate the candidate-generation distribution around the semantic neighborhood of the source sentence. The encoder and decoder then generate a common finite pool of candidate reconstructions using shared randomness, and the encoder transmits an entropy-coded index identifying the candidate that best balances a tradeoff between rate and similarity. We evaluate the resulting rate--semantic-quality tradeoffs on WikiText and European Parliament corpora using embedding-based cosine similarity and bidirectional entailment as semantic quality metrics. Our results show that ACSLM substantially improves semantic quality especially at the ultra-low-rate regime compared with existing works.
\end{abstract}


\section{Introduction}
Semantic compression studies how to represent text with fewer bits or tokens while preserving its meaning rather than its exact surface form. This problem is increasingly relevant in settings where language is transmitted, stored, or reused under resource constraints, including prompt compression, context compression, retrieval-augmented generation, and memory compression for large language models (LLM). Recent works have shown that prompts and contexts can often be shortened substantially while maintaining downstream task performance, for example by identifying informative tokens or compressing demonstrations and retrieved documents before they are passed to an LLM \cite{jiang2023llmlingua,jiang2023longllmlingua,recomp}.
More recently, language compression has been explored via LLMs, where the goal is not necessarily exact reconstruction but preservation of semantic similarity between the source and reconstruction. Our goal is to design and evaluate compression schemes that achieve favorable rate--semantic-distortion tradeoffs with a particular focus on ultra-low rates where lossless reconstruction is not possible but semantic similarity is meaningful for downstream interpretation. 

Classical text compression has largely focused on exact reconstruction. Universal lossless schemes such as Lempel-Ziv exploit repeated substrings and sequential regularities without assuming a known source model, and have become the basis for many practical compressors \cite{ziv1977universal,ziv1978compression}. Modern neural text compressors replace explicit dictionaries with learned predictive models: a language model assigns probabilities to the next token, and these probabilities are combined with entropy or arithmetic coding to recover the original sequence exactly. The classical prediction-compression connection \cite{rissanen1984universal,feder2002universal} is revisited in Language Modeling \cite{deletang2024language}, and is used directly in LLMZip \cite{valmeekam2023llmzip}, which combines language model next-token probabilities with arithmetic coding for lossless English text compression. While these methods demonstrate the compression power of modern language models, they remain tied to exact recovery of the original token sequence. They are therefore not designed to exploit the fact that many sentences, paraphrases, or completions may be semantically equivalent for a downstream reader or model. A growing body of work instead uses language models as semantic priors or decompression engines. Prompt-compression methods such as LLMLingua and variants remove or select tokens to reduce LLM inference cost while preserving downstream task performance \cite{jiang2023llmlingua,jiang2023longllmlingua,pan2024llmlingua2}. Other works study semantic or lossy text compression more directly. \cite{arda2025rate} introduces an information-theoretic
framework for text summarization. \cite{gilbert2023semantic} and \cite{lei2023text+} investigate prompt-based compress–decompress methods using GPT models. The method in \cite{Crossword} uses masking and decoder infilling to remove semantically less informative words and relies on contextual reconstruction at the decoder. More recent predictive-masking approaches such as \cite{aghanya2025lossy} keep tokens with high surprisal scores and use masked language models (MLM) to reconstruct the remaining content. Extensions such as error-bounded predictive coding (EPC) transmit residual information, for example through rank-based corrections or vector-quantization-style refinements, to improve reconstruction quality and approach near-lossless recovery. These methods can achieve meaningful compression below classical lossless baselines such as Lempel--Ziv, but they are primarily designed for moderate-to-high reconstruction fidelity and do not provide a fine-grained rate--distortion tradeoff in the ultra-low rate regime.

Beyond text compression, semantic communication and semantic compression have been formulated in a broader context in \cite{shao2024theory}. For images, where the goal is often to preserve perceptual or semantic content rather than pixel-level fidelity, \cite{arikan2024semantic,lei2023text+} devise low-rate semantic image compression with the use of textual transforms, showing that images can be represented by compact textual descriptions that achieve favorable rate--semantic-distortion behavior relative to conventional codecs.

We view semantic text compression as a channel simulation problem. Since the decoder need not reproduce the source sentence exactly, the encoder can exploit the multiplicity of semantically equivalent reconstructions. We propose Anchored Channel Simulation with Language Models (ACSLM), a method using shared randomized generation to construct a common pool of candidate sentences at both encoder and decoder. The encoder transmits a small anchor, which localizes the candidate distribution around the source meaning, together with an entropy-coded index identifying a candidate that best balances semantic fidelity and rate. This design uses the language model as a semantic prior rather than as a deterministic decompressor: most of the reconstruction burden is carried by shared generation, while communication is reserved for resolving which candidate in the shared pool is closest to the source under the chosen semantic distortion measure. This yields a natural mechanism for operating in low-rate regimes, where exact reconstruction is impossible but semantically faithful reconstruction may still be achievable.

%The contributions can be stated as:
%\begin{enumerate}
%    \item A channel-simulation view of semantic text compression.
%    \item A practical shared-candidate-pool algorithm using predictive masking and randomized infilling. 
%   \item experiments? two semantic scores: cosine similarity, bidirectional entailment? comparison with semantic entropy? low bitrate?
%\end{enumerate}

\section{Problem Formulation}

Let \(\mathcal{K}\) denote the token vocabulary, and let
\(
\mathcal{X}=\bigcup_{n\geq 1}\mathcal{K}^n
\)
denote the set of all finite token sequences. We use \(\mathcal{X}\) as the sentence space, so each sentence is  an element of \(\mathcal{X}\).
Consider the source text segmented into sentences
\(
x_{1:T}=(x_1,\ldots,x_T),
\)
where each sentence
\[
x_t=(k_{t,1},\ldots,k_{t,n_t})
\]
is a finite token sequence. We consider a sequential semantic compression setting in which the encoder observes the source causally at the sentence level. Our formulation follows \cite{Zhang2026}. At time \(t\), the encoder produces a message
\[
    w_t = f_t(x_{1:t},U),
\]
where \(U\) denotes infinite amount of common randomness shared between the encoder and decoder. The decoder then reconstructs the sentence according to
\[
    \hat{x}_t = \varphi_t(w_{1:t},U),
    \qquad t=1,\ldots,T.
\]
In most prior works such as \cite{Crossword,aghanya2025lossy}, $w_t$ is a selected sequence of tokens or words that are then entropy coded for efficient representation. More formally, let $A_t\subseteq\{1,\ldots,n_t\}$ denote a set of token positions selected by the encoder. We write 
\(
x_{t,A_t} \triangleq (k_{t,i} : i\in A_t)
\)
for the corresponding selected tokens, ordered according to their positions
in the original sequence. At the decoder, the communicated
tokens serve as anchors for generating the missing content, often by generating a high-likelihood reconstruction conditioned on the anchors. 

In our work, we expand message $w_t$ to consist of not only a set of selected tokens, but also additional information to further help decoding. Specifically, $w_t$ 
is a tuple of the form $(A_t,x_{t,A_t},K_t(x_t,x_{t,A_t},U))$ where in addition to the selected anchor tokens, an index $K_t$ is communicated. 

\paragraph{Rate}
  We consider the rate to convey message $w_t$ to the decoder. In our work this means that the rate is given by the total rate needed to represent $A_t$, $x_{t,A_t}$, as well as $K_t$. Note that the additional rate for our conveying index $K_t$ ensures a reduction in distortion. 
\paragraph{Semantic Distortion}

We use a general semantic distortion function
\(
d:\mathcal{X}\times\mathcal{X}\to \mathbb{R}_{+},
\)
where \(d(x,\hat{x})\) measures the semantic discrepancy between a source
sentence \(x\) and its reconstruction \(\hat{x}\). Given a sequence of source
sentences \(x_{1:T}=(x_1,\ldots,x_T)\) and reconstructions
\(\hat{x}_{1:T}=(\hat{x}_1,\ldots,\hat{x}_T)\), the average semantic distortion is
defined as
\(
\frac{1}{T}\sum_{t=1}^T d(x_t,\hat{x}_t).
\)

One example is embedding-based cosine distortion. Let
\(
e:\mathcal{X}\to \mathbb{R}^d
\)
denote a fixed sentence embedding map. We  define
\[
d_{\mathrm{cos}}(x,\hat{x})
=
1-\cos(e(x),e(\hat{x}))
=
1-\frac{\langle e(x),e(\hat{x})\rangle}
{\|e(x)\|_2\|e(\hat{x})\|_2}.
\]
This distortion is small when the source and reconstruction have similar
sentence embeddings, and it is zero when their embeddings have identical
directions.

A second example is based on bidirectional entailment. Let
\(
q_{\mathrm{ent}}(a,b)\in[0,1]
\)
denote the probability, score, or indicator that sentence \(a\) entails sentence
\(b\), as computed by a natural language inference (NLI) model. We may define
\[
d_{\mathrm{ent}}(x,\hat{x})
=
1-\frac{1}{2}
\Big(
q_{\mathrm{ent}}(x,\hat{x})
+
q_{\mathrm{ent}}(\hat{x},x)
\Big).
\]
This distortion is small when the reconstruction is not only implied by the
source sentence, but also preserves enough information to imply the source
sentence in return.

Other semantic distortion measures such as BERTScore can also be incorporated in this  framework.

\section{Proposed Algorithm}

\begin{figure*}
\centering
    \includegraphics[width=0.93\textwidth]{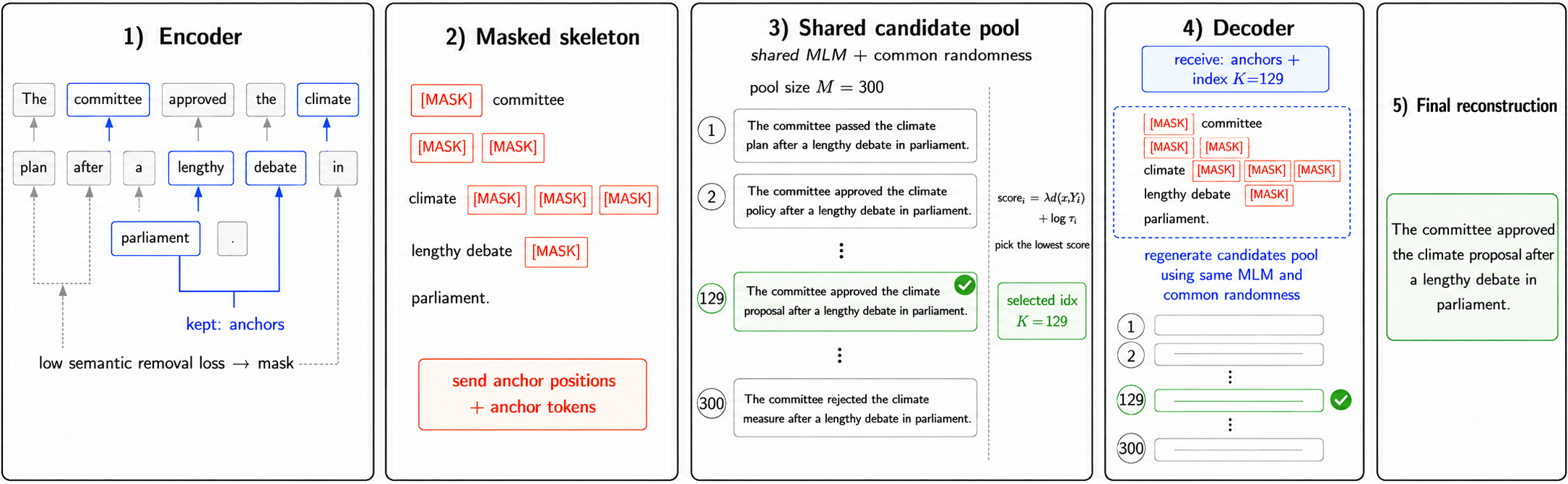}
    \caption{Illustration of the proposed ACSLM framework.}
    \label{fig:illustration}
\end{figure*}

\subsection{Overview}
Our encoder proceeds in two stages. In the first stage, it extracts a compact
anchor description of the source sentence by selecting a subset of semantically
informative tokens. For sentence \(x_t\), the encoder chooses a set
\(A_t\subseteq\{1,\ldots,n_t\}\) and transmits the selected tokens \(x_{t,A_t}\), together
with their positions. These anchors are losslessly compressed and conveyed to the decoder; for example, entropy coded using
arithmetic coding with token probabilities assigned by an auxiliary language
model. The purpose of this stage is to exploit the  structure of natural
language: when enough anchor tokens are revealed, a masked/conditional
language model can often produce a semantically plausible completion by
infilling the missing content. However, as the masking ratio increases, the
anchors provide less information, and standard
infilling may no longer preserve the intended meaning.

The second stage addresses this limitation by adding an indexed selection step
on top of the anchor-based description. Once the anchor information
\((A_t,x_{t,A_t})\) is available to both encoder and decoder, the two sides use the shared randomness to generate a common pool of candidate
reconstructions
\(
Y_{t,1},Y_{t,2},\ldots
\)
from a conditional/masked language model (MLM),  given the anchors. Each candidate $Y_{t,j}$ is also associated with an arrival time \(\tau_{t,j}\) from a unit-rate Poisson process.
The encoder evaluates the candidates using the score
\(
\lambda d(x_t,Y_{t,j})+\log \tau_{t,j},
\)
where \(\lambda\geq 0\)
controls the rate--distortion tradeoff. It then sends the index
\begin{equation}
    K_t
=
\arg\min_j
\left\{
\lambda d(x_t,Y_{t,j})+\log \tau_{t,j}
\right\}.
\label{eq:candidate-score}
\end{equation}
Since the candidate pool is shared, the decoder can reproduce the same pool
and output
\(
\hat{x}_t=Y_{t,K_t}
\)
after receiving only  \(K_t\). %Thus, the total rate consists of the
%rate required to describe the anchor positions and token values, plus the rate
%required to entropy code the selected index.
%\[
%\ell(w_t)
%=
%\ell_S(A_t)
%+
%\ell_X(x_{t,A_t}\mid A_t)
%+
%\ell_K(K_t\mid A_t,x_{t,A_t}).
%\]

\subsection{Justification}
The second stage parallels channel simulation. To see the connection,
consider a source \(X\sim p_X\) and a desired test channel
\(P^{\star}_{Y|X}\). In the classical rate--distortion setting,
\(P^{\star}_{Y|X}\) may be taken as an optimizer of Shannon's rate--distortion function under the distortion measure \(d(\cdot,\cdot)\). It thus satisfies 
\[
P^*_{Y|X}(y|x)
\propto
{
P_Y^*(y)\exp(-\lambda d(x,y))
},
\]
where
\(\lambda\geq 0\) is a Lagrange multiplier, and
\(
P_Y^*(y)
=
\sum_x P_X(x)P^*_{Y|X}(y|x)
\)
is the optimal reconstruction marginal.
The Poisson functional representation (PFR) lemma of \cite{LiElGamal2018SFRL} proposes the following channel simulation method: 
Consider a unit-rate Poisson process with arrival times
\(
0\!<\!\tau_1\!<\!\tau_2\!<\!\cdots,
\)
and mark the arrivals by 
\(
Y_1,Y_2,\ldots \stackrel{\mathrm{i.i.d.}}{\sim} Q_Y
\), independently of the process. Given \(X=x\), the encoder selects
\[
K
=
\arg\min_{j\geq 1}
\tau_j \frac{Q_Y(Y_j)}{P^*_{Y|X=x}(Y_j)}
\]
which simplifies to
\(
K
=
\arg\min_j
\left\{
\lambda d(x,Y_{j})+\log \tau_{j}
\right\}
\)
when $Q_Y= P^*_{Y}$.
\cite{LiElGamal2018SFRL} shows that 
\(
Y_K\sim P^*_{Y|X=x}
\) and the rate--distortion performance is  near-optimal.

Our proposed algorithm can be viewed as a practical, finite-pool approximation to
channel simulation based on PFR. If the proposal distribution induced by the anchors is close to the relevant reproduction distribution for the source sentence, then the selected candidate can approximate a sample from a desirable semantic test channel at low additional communication cost. The first-stage anchors are therefore not merely a baseline compression mechanism; they shape the proposal distribution from which the shared candidate pool is generated. Without this conditioning, an unconditional language-model proposal \(Q_Y\) would be too broad: most candidates in a finite pool would be semantically unrelated to \(x_t\), and an infeasibly large pool would be needed before a good reconstruction appears. By communicating a small number of informative anchor tokens, the encoder concentrates the shared proposal distribution around plausible semantic neighborhoods of the source sentence. The second-stage index then selects a reconstruction within this neighborhood, improving semantic fidelity beyond what is obtained by random infilling or maximum-likelihood completion from the anchors alone.

%Intuitively, the anchors and the index play complementary roles. The anchors
%move the conditional generation distribution toward reconstructions that are
%already plausible for the source sentence, while the index selects one candidate
%from this shared pool that is especially close to the original sentence under
%the semantic distortion. 
One notes that if many anchors are transmitted, the conditional
generation model may already produce good reconstructions, and the additional
index can be small or even unnecessary. If fewer anchors are transmitted, the
candidate pool becomes more diverse and the index provides an inexpensive way
to select a better reconstruction than a random or maximum-likelihood
completion. Importantly, the cost of the second stage is not simply
\(\log M\), where \(M\) is the pool size. When the selected indices are entropy
coded, the average index cost is determined by the distribution of \(K_t\),
allowing the method to benefit from a large shared pool while paying only the
description length of the selected candidate index.
\begin{remark}
Note that, in the algorithmic operation described above, the past reconstructions
$\hat{X}^{t-1}$ may also serve as side information shared by the encoder and the
decoder,  in particular  as conditioning context when generating
the candidate pool. Such conditioning is used, for example, in the theoretical results of~\cite{Zhang2026}, where rate--distortion--perception coding theorems are developed for general stochastic sources. In the experiments reported in this paper, however, we do not utilize past reconstructions as side information. Incorporating such conditioning is expected to improve compression performance, at the cost of increased computational complexity.
\end{remark}

\subsection{Algorithm}

In this subsection, we  provide the details of our algorithm.

\paragraph{Anchor selection at encoder} Our anchor selection method operates on word level and follows the method of \cite{Crossword}. For each word occurrence \(o_{t,\ell}\) in sentence \(x_t\), define \(x_t^{(-\ell)}\) as the sentence obtained by replacing only that occurrence \(o_{t,\ell}\) by the placeholder symbol ``\(\#\)''. The semantic removal loss of this word occurrence is
\begin{equation}
\label{eq:occurrence-loss}
    \Delta_{t,\ell}=1-\frac{\langle e(x_t),e(x_t^{(-\ell)})\rangle}{\|e(x_t)\|_2\|e(x_t^{(-\ell)})\|_2} .
\end{equation}
We use masking ratio $\rho$ to control the maximum number of token positions that may be masked
\(
    \lceil \rho n_t\rceil .
\)
We mask the lowest-loss word occurrences according to the masked token budget. Note that all tokens of selected words are masked. Specifically, we denote the masked token set to be \(\mathcal M_t\). Consequently, the final mask always satisfies \(|\mathcal M_t|\leq \lceil \rho n_t\rceil\).
\paragraph{Masked skeleton construction and transmission at encoder}Denote \(\mathcal A_t=\{1,\ldots,n_t\}\setminus \mathcal M_t\) to be the anchored token set. Given \(\mathcal M_t\), the encoder forms a masked skeleton by keeping the anchored tokens and replacing the masked tokens by the mask token \([\mathrm{MASK}]\). The encoder then transmits the compact anchor information containing the anchored positions and the anchored tokens. In particular, the anchored tokens are encoded using arithmetic coding with shared Zipf distribution, and anchor positions in binary string are encoded using the shorter of enumerative and run-length codes.

\paragraph{Candidate pool generation and selection at both encoder and decoder}We assume the encoder and decoder share a seed (common randomness) and a conditional masked language model. After the anchor is selected and shared with the decoder, the encoder and decoder generate a common candidate pool from the masked skeleton.  Let \(M\) be the candidate pool size. At time $t$, for encoding sentence $x_t$, the encoder and decoder generate candidates \(Y_{t,i},\ i=1,\ldots, M\) using the shared masked language model. The encoder also assigns a unit-rate Poisson arrival time \(\tau_{t,i}\) to candidate \(i\). Among these candidates, index $K_t$ is chosen following \eqref{eq:candidate-score}.

The selected index \(K_t\) is then transmitted to the decoder losslessly. In particular, we use arithmetic coding when the  model distribution is assumed to be a Zipf distribution with exponent $c$, where $c$ is a parameter that we tune based on the masking ratio $\rho$. This is because the scheme favors candidates with smaller indices, making the distribution of $K_t$ similar to Zipf distribution in many cases. The decoder then finds \(Y_{t,K_t}\) in the shared candidate pool and outputs $\hat x_t=Y_{t,K_t}$.

\begin{algorithm}[t]
\caption{ACSLM: Encoder}
\label{alg:encoder}
\begin{algorithmic}[1]
\STATE \textbf{Input:} source sentences \(x_{1:T}\), masking ratio \(\rho\), candidate-pool size \(M\), score distortion weight \(\lambda\)
%\STATE \textbf{Initialization:}  index stream \(\mathcal{I}\leftarrow \emptyset\)
\FOR{each sentence \(x_t\)}
    \STATE \hspace{-\algorithmicindent}\textbf{Stage I: Anchor selection and  coding}
    \STATE Tokenize \(x_t\) and set token masking budget \(\lceil \rho n_t\rceil\)
    \STATE Extract word occurrences \(o_{t,1},\ldots,o_{t,L_t}\) and their corresponding token spans
    \STATE Compute the semantic removal loss \(\Delta_{t,\ell}\) in \eqref{eq:occurrence-loss} for each word occurrence
    \STATE Select anchor positions \(A_t\) by keeping words in decreasing order of \(\Delta_{t,\ell}\) until anchor token budget is reached
    \STATE Losslessly encode the anchor information \((A_t,x_{t,A_t})\)
    
    \STATE \hspace{-\algorithmicindent}\textbf{Stage II: Candidate generation and index selection}
    \STATE Using \((A_t,x_{t,A_t})\) and shared randomness \(U\), generate a shared candidate pool
    \[
        \{(\tau_{t,j},Y_{t,j})\}_{j=1}^M,
        \qquad
        Y_{t,j}\sim Q_{\mathrm{MLM}}(\cdot\mid A_t,x_{t,A_t})
    \]
    \STATE Select \(K_t\) according to \eqref{eq:candidate-score}
    \STATE Losslessly encode the selected index $K_t$
\ENDFOR
\STATE \textbf{Output:} compressed message consisting of the anchored tokens, anchored positions and the candidate indices
\end{algorithmic}
\end{algorithm}

\begin{algorithm}[t]
\caption{ACSLM: Decoder}
\label{alg:decoder}
\begin{algorithmic}[1]
\STATE \textbf{Input:} compressed message from the encoder
\FOR{each sentence index \(t\)}
    \STATE Decode the anchor information \((A_t,x_{t,A_t})\) from the compressed message
    \STATE Reconstruct the masked skeleton by placing anchored tokens at the decoded positions and \([\mathrm{MASK}]\) elsewhere
    \STATE Generate the candidate pool \(Y_{t,1},\ldots,Y_{t,M}\) from the masked skeleton using the shared MLM 
    \STATE Decode the selected candidate index \(K_t\)
    \STATE Set \(\hat x_t=Y_{t,K_t}\)
\ENDFOR
\STATE \textbf{Output:} reconstructed text \(\hat x_{1:T}\)
\end{algorithmic}
\end{algorithm}

\begin{figure*}
    \centering
    \includegraphics[width=0.91\textwidth]{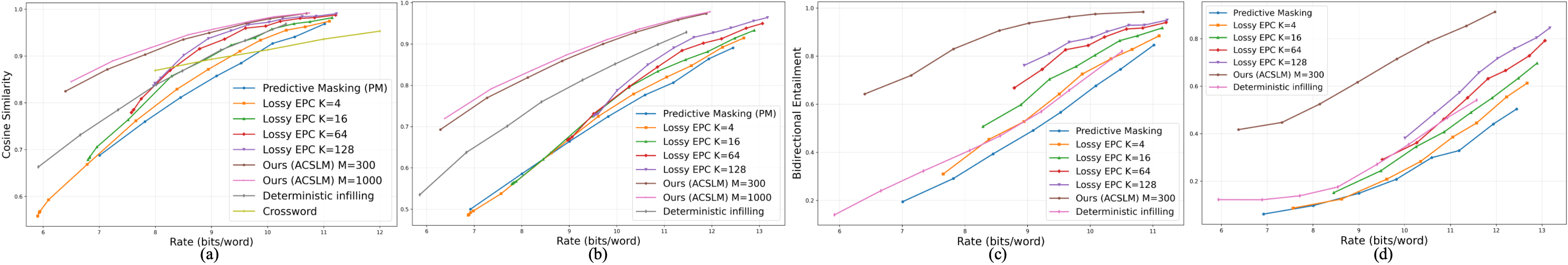}
    \caption{Rate--semantic-similarity results for (a) cosine similarity evaluated on European Parliament source, (b) cosine similarity evaluated on \texttt{WikiText-103} source, (c) bidirectional entailment evaluated on European Parliament source, and (d) bidirectional entailment evaluated on \texttt{WikiText-103} source.}
    \label{fig:results}
\end{figure*}

\section{Experiments}

\subsection{Experiment Setup}

We evaluate rate--semantic-quality tradeoffs on fixed 100-sentence source corpora.  Each run uses exactly one text corpus with 100 sentences from source either \texttt{WikiText-103} raw test split or European Parliament \cite{Euro}. From both sources, we use 3 deterministic sentence ranges as 3 corpora. We compute the rate in bits/word and evaluate the semantic similarity based on the total 300 sentences for each source.

All schemes in the following conducted experiments use the same off-the-shelf masked language model (MLM) and tokenizer \texttt{FacebookAI/roberta-large} without further fine-tuning. We use cosine similarity between sentence embeddings and bidirectional entailment as semantic similarity metrics. The sentence embeddings are computed using the model \texttt{sentence-transformers/all-MiniLM-L6-v2}, and the bidirectional embedding score is computed using NLI model \texttt{microsoft/deberta-large-mnli}. The experiments are conducted on GPU \texttt{NVIDIA RTX A5000}.

For our proposed algorithm, we run the experiments with candidate pool size $M=300, 1000$. For each candidate pool size, we sweep over $\lambda=30, 100, 500, 2000$ and take the upper envelope as the curve. We sweep the masking ratio $\rho$ from $0.4$ to $0.9$. We compare our method with the following schemes.

\paragraph{Predictive Masking (PM)}

Predictive Masking \cite{aghanya2025lossy} operates at the token level. For each token $k_i$, the encoder computes the MLM surprisal score \(s_i=-\log_2q_\theta(k_i|K_{\backslash i})\) and mask the tokens with the lowest surprisal. The decoder reconstructs masked tokens by deterministic confidence-ordered MLM infilling.

\paragraph{Lossy EPC}

Lossy EPC \cite{aghanya2025lossy} starts from the same PM mask set.  For a masked position \(i\), let \(r_i\) be the rank of the true source token under the decoder MLM distribution at that position, with rank one corresponding to the selected token by PM. The encoder transmits a correction flag for ranks in the interval \(2\leq r_i\leq K\).
If \(r_i=1\) or \(r_i>K\), no correction is sent. Therefore, lossy EPC transmits kept positions, kept tokens, a flag stream and a rank stream of corrections. We implement lossy EPC with \(K\in\{4,16,64,128\}\) in experiments.

\paragraph{Deterministic infilling}This scheme is designed as a baseline in this paper. It uses exactly the same encoder as the proposed scheme, while the decoder uses MLM confidence-ordered deterministic infilling for reconstruction.

\paragraph{Crossword}The masking policy in our proposed algorithm follows Crossword \cite{Crossword}. However, Crossword masks the words with "\#" and transmits the masked corpus to the decoder using Lempel--Ziv. The paper designs a transformer-based structure for the decoder to recover the masked words, which needs to be trained. Since there is no open-source code for Crossword found, we plot the reported rate--cosine-similarity results in the paper tested on European Parliament corpora \cite{Euro} in Fig. \ref{fig:results}(a), the figure of European Parliament results with cosine similarity as the semantic similarity metric.

\subsection{Experiment Results}

% \begin{figure}
%     \centering
%     \includegraphics[width=1\linewidth]{Euro_CS.png}
%     \caption{Rate-cosine similarity results for European Parliament source.}
%     \label{Fig.EURO_CS}
% \end{figure}

% \begin{figure}
%     \centering
%     \includegraphics[width=1\linewidth]{Wiki_CS.png}
%     \caption{Rate-cosine similarity results for \texttt{WikiText-103} source.}
%     \label{Fig.WIKI_CS}
% \end{figure}

Fig. \ref{fig:results}(a) and \ref{fig:results}(b) show the rate--cosine-similarity results for European Parliament source corpora and \texttt{WikiText-103} source corpora, respectively. For European Parliament source corpora, we observe that at lower rates our proposed method ACSLM outperform all the other methods substantially. With candidate pool size increasing from $M=300$ to $M=1000$, we see an improvement in cosine similarity, especially at lower rates. For lossy EPC method, it is worth noting that the left end of the curves for $K=4,16,64,128$ is nearly the lowest rate they can achieve with any masking ratio lower than $1$. As $K$ increases, the cosine similarity increases while the lowest rate lossy EPC can achieve also increases. Therefore, although lossy EPC with large $K$ can have a competitive performance as our proposed method for European Parliament source, they are limited to a relatively high compression rate while our method is not. We also observe that our channel simulation method has a great improvement over deterministic infilling. Additionally, Crossword has a better performance than lossy EPC at lower bit rates but is surpassed by lossy EPC and deterministic infilling at high bit rates.

For \texttt{WikiText-103} source, ACSLM surpasses all other methods more significantly. In particular, we see a substantial performance drop for lossy EPC. This is because there are more complicated academic words in \texttt{WikiText-103}, for example some paleontology concepts like "Doleserpeton", "dissorophoids" and "protolissamphibian", which may be tokenized into several tokens, and given a limited token anchor budget, the token skeleton masked using Predictive Masking may not contain all of the tokens spanning the same word. For the masked tokens in the complicated words, even though there are unmasked tokens in the same word, it is still difficult for MLM to do the correct infilling at that position, and the rank of the true token might be large so that the encoder cannot send corrections given a limited $K$.

% \begin{figure}
%     \centering
%     \includegraphics[width=1\linewidth]{Euro_EN.png}
%     \caption{Rate-bidirectional entailment results for European Parliament source.}
%     \label{Fig.EURO_EN}
% \end{figure}

% \begin{figure}
%     \centering
%     \includegraphics[width=1\linewidth]{Wiki_EN.png}
%     \caption{Rate-bidirectional entailment results for \texttt{WikiText-103} source.}
%     \label{Fig.WIKI_EN}
% \end{figure}

Fig. \ref{fig:results}(c) and \ref{fig:results}(d) show the rate--bidirectional-entailment results for European Parliament source and \texttt{WikiText-103} source, where ACSLM outperforms all the other methods more significantly. This shows the flexibility of our method, since we can insert any semantic similarity metric into our structure, choose the anchors based on this metric and select the best reconstruction under the same metric in the candidate pool.

% Note that, if we use a compression method designed based on
% cosine similarity between source and entailment-oriented reconstruction, we have the results as shown in "ACSLM for entailment" curves in Fig.\ref{fig:results} (vice versa for "ACSLM for cosine similarity"). The reconstruction quality is not comparable to ACSLM incorporated with evaluation metric, which demonstrates the importance of incorporating the target semantic measure in ACSLM framework.

\begin{remark}
    We can also insert other MLMs into our framework and optionally fine-tune the model to make our structure perform better towards a target dataset or a downstream task.
\end{remark}

\section{Conclusions}

We studied semantic text compression in the ultra-low-rate regime, where lossless compression is prohibitively expensive and the decoder must instead reconstruct meaning from  limited information. We proposed Anchored Channel Simulation with Language Models (ACSLM), a two-stage compression framework that combines losslessly transmitted anchor tokens with language-model-based randomized reconstruction. In the first stage, the encoder selects a small set of informative tokens and communicates them to the decoder, thereby inducing a shared conditional reconstruction distribution. In the second stage, the encoder and decoder use the anchors, together with shared randomness, to generate a common pool of candidate reconstructions. The encoder then selects a candidate that best balances semantic fidelity and rate, and communicates its index using entropy coding. Our experiments show that ACSLM substantially improves rate--semantic-similarity tradeoffs over related baselines.
 %Future work includes developing a finite-pool theory for language-model-based channel simulation, characterizing the interplay between candidate-pool size, proposal mismatch, anchor selection, entropy-coded index rate, and the target semantic distortion. Another important direction is extending the framework to prompt and context compression, where the relevant distortion is not token-level fidelity but the preservation of downstream model behavior.

\newpage

\bibliographystyle{IEEEtran}
\bibliography{ACSLM}

@ARTICLE{LiElGamal2018SFRL,
  author  = {Li, Cheuk Ting and El Gamal, Abbas},
  title   = {Strong Functional Representation Lemma and Applications to Coding Theorems},
  journal = {IEEE Transactions on Information Theory},
  year    = {2018},
  volume  = {64},
  number  = {11},
  pages   = {6967--6978},
  month   = nov,
  doi     = {10.1109/TIT.2018.2865570}
}

@inproceedings{jiang2023llmlingua,
  author    = {Huiqiang Jiang and Qianhui Wu and Chin-Yew Lin and Yuqing Yang and Lili Qiu},
  title     = {{LLMLingua}: Compressing Prompts for Accelerated Inference of Large Language Models},
  booktitle = {Proceedings of the 2023 Conference on Empirical Methods in Natural Language Processing},
  year      = {2023},
  pages     = {13358--13376},
  month     = dec,
  doi       = {10.18653/v1/2023.emnlp-main.825}
}

@inproceedings{jiang2023longllmlingua,
  author    = {Huiqiang Jiang and Qianhui Wu and Xufang Luo and Dongsheng Li and Chin-Yew Lin and Yuqing Yang and Lili Qiu},
  title     = {{LongLLMLingua}: Accelerating and Enhancing {LLM}s in Long Context Scenarios via Prompt Compression},
  booktitle = {Proceedings of the 62nd Annual Meeting of the Association for Computational Linguistics (Volume 1: Long Papers)},
  year      = {2024},
  pages     = {1658--1677},
  month     = aug,
  doi       = {10.18653/v1/2024.acl-long.91}
}

@inproceedings{pan2024llmlingua2,
  author    = {Zhuoshi Pan and Qianhui Wu and Huiqiang Jiang and Menglin Xia and Xufang Luo and Jue Zhang and Qingwei Lin and Victor R{\"u}hle and Yuqing Yang and Chin-Yew Lin and H. Vicky Zhao and Lili Qiu and Dongmei Zhang},
  title     = {{LLMLingua}-2: Data Distillation for Efficient and Faithful Task-Agnostic Prompt Compression},
  booktitle = {Findings of the Association for Computational Linguistics: ACL 2024},
  year      = {2024},
  pages     = {963--981},
  month     = aug,
  doi       = {10.18653/v1/2024.findings-acl.57}
}

@inproceedings{gilbert2023semantic,
  author    = {Henry Gilbert and Michael Sandborn and Douglas C. Schmidt and Jesse Spencer-Smith and Jules White},
  title     = {Semantic Compression with Large Language Models},
  booktitle = {2023 Tenth International Conference on Social Networks Analysis, Management and Security (SNAMS)},
  year      = {2023},
  pages     = {1--8},
  month     = nov,
  doi       = {10.1109/SNAMS60348.2023.10375400}
}

@inproceedings{Crossword,
  author    = {Mingxiao Li and Rui Jin and Liyao Xiang and Kaiming Shen and Shuguang Cui},
  title     = {{CROSSWORD}: A Semantic Approach to Text Compression via Masking},
  booktitle = {{IEEE} International Conference on Acoustics, Speech and Signal Processing, {ICASSP} 2024},
  year      = {2024},
  pages     = {9171--9175},
  month     = apr,
  doi       = {10.1109/ICASSP48485.2024.10447857}
}

@article{ziv1978compression,
  title={Compression of individual sequences via variable-rate coding},
  author={Ziv, Jacob and Lempel, Abraham},
  journal={IEEE Transactions on Information Theory},
  volume={24},
  number={5},
  pages={530--536},
  year={1978},
  publisher={IEEE}
}

@article{ziv1977universal,
  title={A universal algorithm for sequential data compression},
  author={Ziv, Jacob and Lempel, Abraham},
  journal={IEEE Transactions on Information Theory},
  volume={23},
  number={3},
  pages={337--343},
  year={1977},
  publisher={IEEE}
}

@inproceedings{recomp,
  title={RECOMP: Improving Retrieval-Augmented LMs with Compression and Selective Augmentation},
  author={Xu, Fangyuan and Shi, Weijia and Choi, Eunsol},
  booktitle={ICLR},
  year={2024}
}

@article{feder2002universal,
  title={Universal prediction of individual sequences},
  author={Feder, Meir and Merhav, Neri and Gutman, Michael},
  journal={IEEE transactions on Information Theory},
  volume={38},
  number={4},
  pages={1258--1270},
  year={2002},
  publisher={IEEE}
}

@article{rissanen1984universal,
  title={Universal Coding, Information, Prediction, and Estimation},
  author={Rissanen, Jorma},
  journal={IEEE Transactions on Information Theory},
  volume={30},
  number={4},
  pages={629--636},
  year={1984}
}

@inproceedings{deletang2024language,
  title={Language modeling is compression},
  author={Del{\'e}tang, Gr{\'e}goire and Ruoss, Anian and Duquenne, Paul-Ambroise and Catt, Elliot and Genewein, Tim and Mattern, Christopher and Grau-Moya, Jordi and Wenliang, Li Kevin and Aitchison, Matthew and Orseau, Laurent and others},
  booktitle={International Conference on Learning Representations},
  volume={2024},
  pages={14165--14181},
  year={2024}
}

@article{valmeekam2023llmzip,
  title={Llmzip: Lossless text compression using large language models},
  author={Valmeekam, Chandra Shekhara Kaushik and Narayanan, Krishna and Kalathil, Dileep and Chamberland, Jean-Francois and Shakkottai, Srinivas},
  journal={arXiv preprint arXiv:2306.04050},
  year={2023}
}

@article{aghanya2025lossy,
  title={The Lossy Horizon: Error-Bounded Predictive Coding for Lossy Text Compression (Episode I)},
  author={Aghanya, Nnamdi and Li, Jun and Wang, Kewei},
  journal={arXiv preprint arXiv:2510.22207},
  year={2025}
}

@inproceedings{lei2023text+,
  author    = {Eric Lei and Yi{\u{g}}it Berkay Uslu and Hamed Hassani and Shirin Saeedi Bidokhti},
  title     = {{Text + Sketch}: Image Compression at Ultra Low Rates},
  booktitle = {{ICML} 2023 Workshop on Neural Compression: From Information Theory to Applications},
  year      = {2023}
}

@inproceedings{Euro,
  author    = {Philipp Koehn},
  title     = {{Europarl}: A Parallel Corpus for Statistical Machine Translation},
  booktitle = {Proceedings of Machine Translation Summit X: Papers},
  year      = {2005},
  pages     = {79--86},
  month     = sep
}

@inproceedings{arda2025rate,
  title={A rate-distortion framework for summarization},
  author={Arda, Enes and Yener, Aylin},
  booktitle={2025 IEEE International Symposium on Information Theory (ISIT)},
  pages={1--6},
  year={2025},
  organization={IEEE}
}

@article{shao2024theory,
  title={A theory of semantic communication},
  author={Shao, Yulin and Cao, Qi and G{\"u}nd{\"u}z, Deniz},
  journal={IEEE Transactions on Mobile Computing},
  volume={23},
  number={12},
  pages={12211--12228},
  year={2024},
  publisher={IEEE}
}

@inproceedings{arikan2024semantic,
  title={Semantic image compression using textual transforms},
  author={Arikan, Lara and Weissman, Tsachy},
  booktitle={2024 IEEE International Symposium on Information Theory Workshops (ISIT-W)},
  pages={1--6},
  year={2024},
  organization={IEEE}
}

@inproceedings{Zhang2026,
  title={Sequential Rate-Distortion-Perception Trade-offs for Temporally Correlated Sources},
  author={Zhang, Jinheng and Javidi, Tara and {Saeedi Bidokhti}, Shirin},
  booktitle={2026 IEEE International Symposium on Information Theory},
  year={2026},
  organization={IEEE}
}

\end{document}